%% file: gamma26_proceedings_revised.tex
\documentclass[a4paper, 10pt, twocolumn]{article}
\input{gamma26-template}

\usepackage[british]{babel}

\DeclareFieldFormat[article,inproceedings,incollection]{title}{%
    \iffieldundef{doi}
        {#1}
        {\href{https://doi.org/\thefield{doi}}{#1}}%
}

\title{From MeV to PeV: supernova remnants across the gamma-ray sky}

\author{
    \authorstyle{Marianne Lemoine-Goumard\textcolor{GammaDarkGreen}{\textsuperscript{1}}}
    \newline\newline
    {\footnotesize
        \textsuperscript{\color{GammaDarkGreen}1}\institution{Universit\'e de Bordeaux, CNRS, LP2i Bordeaux, UMR 5797, F-33170 Gradignan, France.}
    }\\
}
\date{\today}
\newcommand{\website}{\href{https://plan.events.mpg.de/event/543/}{Proceedings of the 9th Heidelberg Gamma-Ray Symposium}}

\begin{document}
\sansmath\maketitle
\thispagestyle{fancy}

\begin{abstract}
Recent advances in gamma-ray astronomy offer new perspectives on the role of supernova remnants (SNRs) in the acceleration of Galactic cosmic rays (CRs). Spatially resolved observations and the extension of gamma-ray measurements to ultra-high energies provide complementary constraints on particle acceleration and transport throughout SNR evolution, revealing environments where different particle populations and acceleration sites coexist. Searches for escaped CRs also open new avenues for identifying other classes of accelerators, while novae allow us to probe shock acceleration in real time. We review these developments and discuss how CTAO, in synergy with other observatories, will advance our understanding of the origin of Galactic CRs.
\end{abstract}

\section{Introduction: identifying the highest-energy accelerators}

Understanding the contribution of supernova remnants to Galactic CRs up to the knee is a central goal of gamma-ray astronomy. The complementary capabilities of gamma-ray observatories are crucial in addressing this question. The \textit{Fermi} Large Area Telescope (LAT), with its wide field of view and high duty cycle, regularly surveys the entire sky at MeV and GeV energies, although its angular resolution is limited, particularly at lower energies. Imaging atmospheric Cherenkov telescopes (IACTs) provide excellent angular and energy resolution at very high energies (VHE, $E_\gamma>100$ GeV), albeit with a narrower field of view and a lower duty cycle. Ground-based particle detector arrays such as HAWC and LHAASO offer wide fields of view, high duty cycles and access to ultra-high energies (UHE, $E_\gamma>100$~TeV), but generally have poorer angular resolution than IACTs. Exploiting these complementary capabilities is essential to disentangle emission components, identify the underlying particle populations and pinpoint their acceleration sites.

In diffusive shock acceleration (DSA), the acceleration time scales as $D(E)/v_{\rm sh}^{2}$, where $D(E)$ is the diffusion 
coefficient and $v_{\rm sh}$ the shock velocity. Acceleration to PeV energies therefore requires fast shocks and efficient 
particle confinement, which may be achieved through magnetic-field amplification driven by escaping CRs 
\cite{bell2013}. As the shock decelerates and the conditions for magnetic-field amplification evolve, the maximum energy 
generally decreases after an early peak. Theoretical calculations suggest that ordinary Type Ia and core-collapse SNRs are unlikely to accelerate protons up to the knee. Only rare, particularly energetic core-collapse 
explosions expanding into dense circumstellar environments may reach PeV energies, and even then only during a brief 
phase of their evolution \cite{cristofari2020,diesing2023}.

Identifying a hadronic PeVatron requires more than detecting UHE gamma rays. Gamma rays from the Crab Nebula have been detected up to 1.1~PeV by LHAASO \cite{caoCrab2021}, consistent with predominantly inverse-Compton (IC) emission. Nevertheless, the spectral softening expected in the Klein--Nishina regime makes a very hard UHE spectrum a strong indication of a hadronic contribution. Moreover, protons accelerated early in an SNR's evolution may subsequently illuminate nearby molecular clouds. The morphology of the gamma-ray emission therefore does not necessarily reveal the location of the accelerator. Spatially resolved gamma-ray spectroscopy combined with multi-wavelength observations is essential to identify the accelerators and reconstruct their history.

\section{Novae: observing shock acceleration in real time}

While particle acceleration in SNRs must largely be reconstructed from snapshots at different ages, novae allow us to follow it over days to weeks. In the 2021 eruption of the recurrent symbiotic nova RS~Ophiuchi, interaction of the ejecta with the dense wind of the red-giant companion produced gamma rays detected with \textit{Fermi}-LAT \cite{cheungRSOph2022}, H.E.S.S. \cite{novaHESS2022}, \mbox{MAGIC} \cite{novaMAGIC2022} and LST-1 \cite{abeRSOph2025}. The TeV light curve peaked about two days after the GeV light curve. A joint analysis including LST-1 data favours a hadronic scenario in which the proton cutoff energy increased from about 0.3 to 1.6~TeV between days 1 and 4 \cite{abeRSOph2025}, directly probing the evolution of particle acceleration. The evidence for VHE emission from the classical nova MGAB-V207 \cite{fauverge2025} suggests that internal shocks may accelerate particles efficiently even without the dense wind of a giant companion.

Diesing and Metzger \cite{diesingMetzger2026} developed a unified model connecting classical nova outflows, internal shocks and non-thermal emission. Time-resolved gamma-ray spectroscopy probes the evolving balance between particle acceleration, magnetic-field amplification and energy losses. With its sensitivity and rapid follow-up capabilities, CTAO will complement GeV monitoring and multi-wavelength observations, testing the shock physics invoked for SNRs in real time.

\section{Young remnants: acceleration efficiency and maximum energy}

On much longer timescales, Kepler and Tycho provide complementary tests of shock acceleration in remnants with well-known ages. Kepler, a historical Type Ia remnant interacting with dense circumstellar material, has been detected with H.E.S.S. and \textit{Fermi}-LAT \cite{hesskepler2022,acero2022}. Optical and X-ray proper motions and estimates of the surrounding densities allow us to constrain the emission from different regions. The denser northwestern interaction region can produce GeV gamma rays through pion decay, while faster shocks elsewhere favour synchrotron and IC emission by electrons. Depending on the magnetic field, either of these regions may dominate at TeV energies. The inferred maximum proton energy is below PeV energies, while the local proton energy budget amounts to about 4\% of the available local kinetic energy \cite{acero2022}. In Tycho, the spectral softening from GeV to TeV energies constrains the maximum particle energy \cite{archambaultTycho2017}.

In young shell-type remnants evolving in tenuous media, even efficient proton acceleration may yield faint pion-decay emission. Hard GeV spectra in such environments are often interpreted in terms of IC scattering by electrons. SN~1006 illustrates the value of spatially resolved spectroscopy. Both bright limbs are resolved by H.E.S.S. \cite{acero2010} and detected in 15 years of \textit{Fermi}-LAT data \cite{lemoine2025}. The northeastern limb has a hard photon index ($1.7\pm0.1_{\rm stat}\pm0.1_{\rm syst}$), while the southwestern limb has a softer spectrum ($2.2\pm0.1_{\rm stat}\pm0.1_{\rm syst}$). A model with ambient densities of $0.035$ and $0.35~\mathrm{cm}^{-3}$, respectively, suggests a substantial hadronic contribution in the SW, despite the IC-dominated emission in the NE. The inferred proton energy is about $2.6\times10^{49}$~erg for both limbs, consistent with efficient acceleration inferred from X-ray observations \cite{giuffrida2022}, while the proton cutoff energy remains to be determined.

In RX~J1713.7$-$3946, Kawabata et al. \cite{kawabata2026} identified X-ray hotspots upstream of the forward shock using archival Chandra data. Interpreting them as synchrotron emission from secondary electrons produced in hadronic interactions, the authors inferred an upstream magnetic field of about $10~\mu\mathrm{G}$ and a present-day maximum proton energy below the PeV domain, without excluding an earlier PeVatron phase. This interpretation illustrates the complementarity of spatially resolved X-ray and gamma-ray observations.

Spatially resolved observations with CTAO will allow us to test whether different shock regions dominate the TeV emission in Kepler. In SN~1006, they will help determine whether the spectral asymmetry persists at TeV energies and constrain the still unknown maximum energy of accelerated particules.

\section{IC~443 and G189.6$+$3.3: two remnants, multiple accelerators?}
\label{sec:ic443}

In contrast, more evolved remnants interacting with dense gas provide favourable conditions for detecting hadronic emission. The pion-decay feature detected with \textit{Fermi}-LAT in IC~443 and W44 \cite{ackermann2013} provided direct evidence of relativistic protons in SNRs. In IC~443, the GeV and TeV emission broadly traces shocked gas, but recent observations have revealed additional structures around this prototypical hadronic accelerator.

\begin{figure*}[t]
    \centering
    \includegraphics[height=4.5cm]{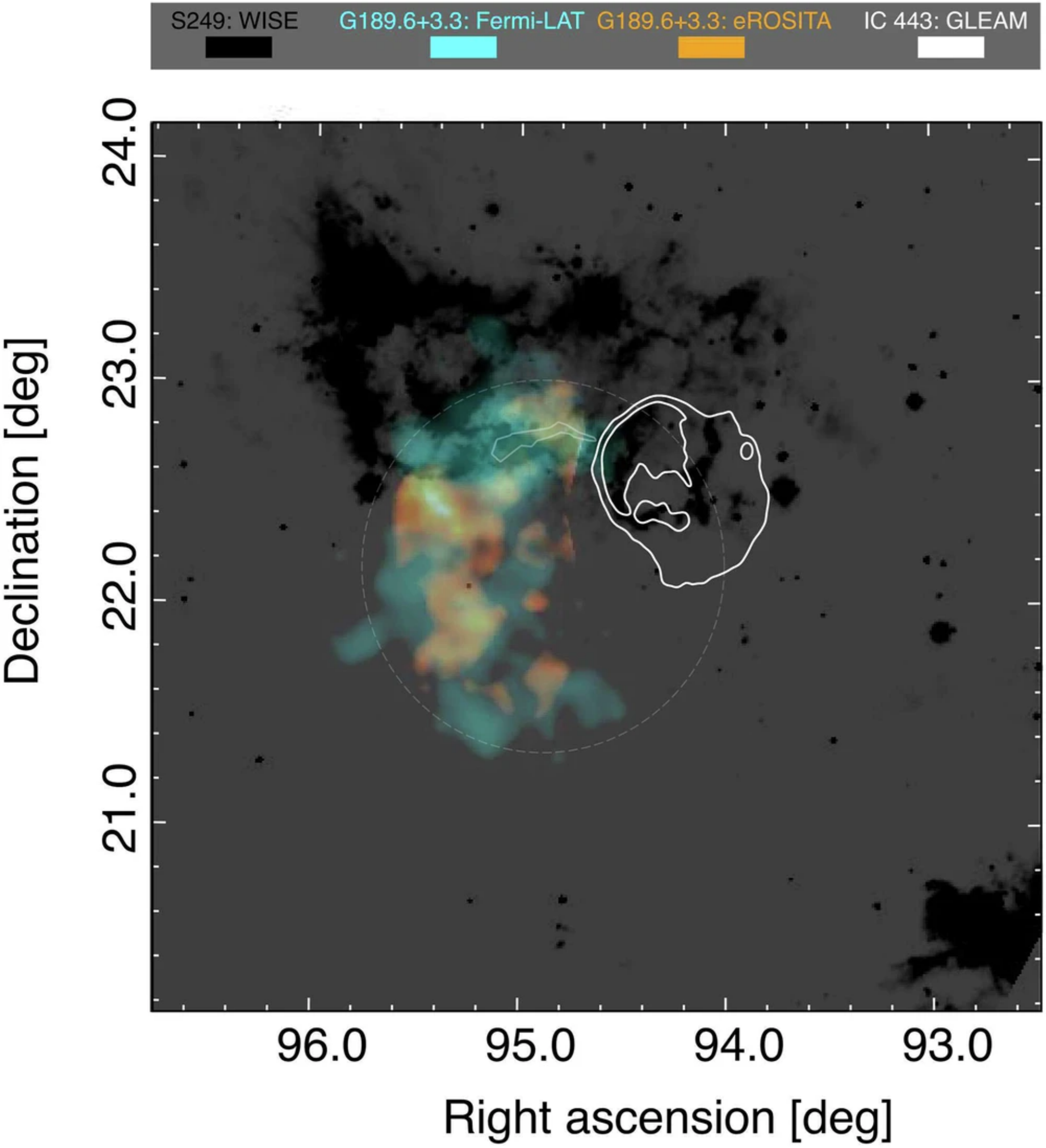}
    \hspace{0.5cm}
    \includegraphics[height=4.5cm]{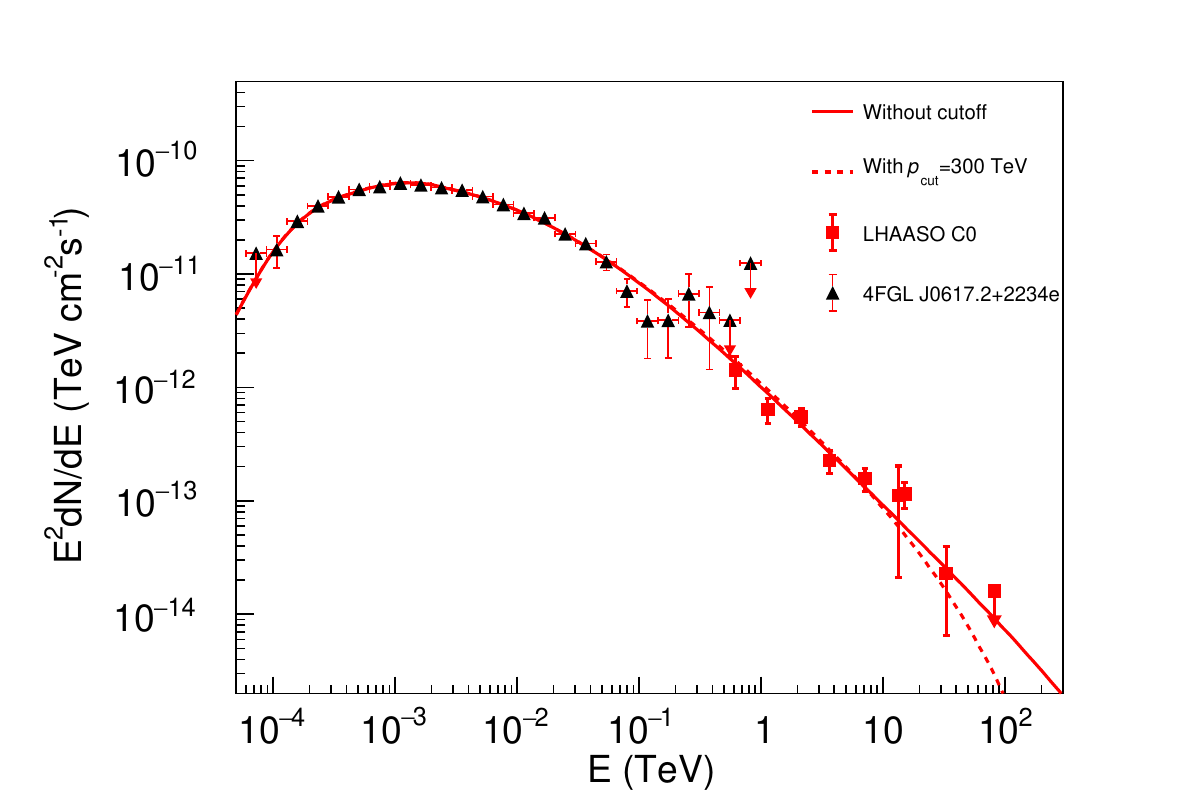}
    \hspace{0.5cm}
    \includegraphics[height=4.5cm]{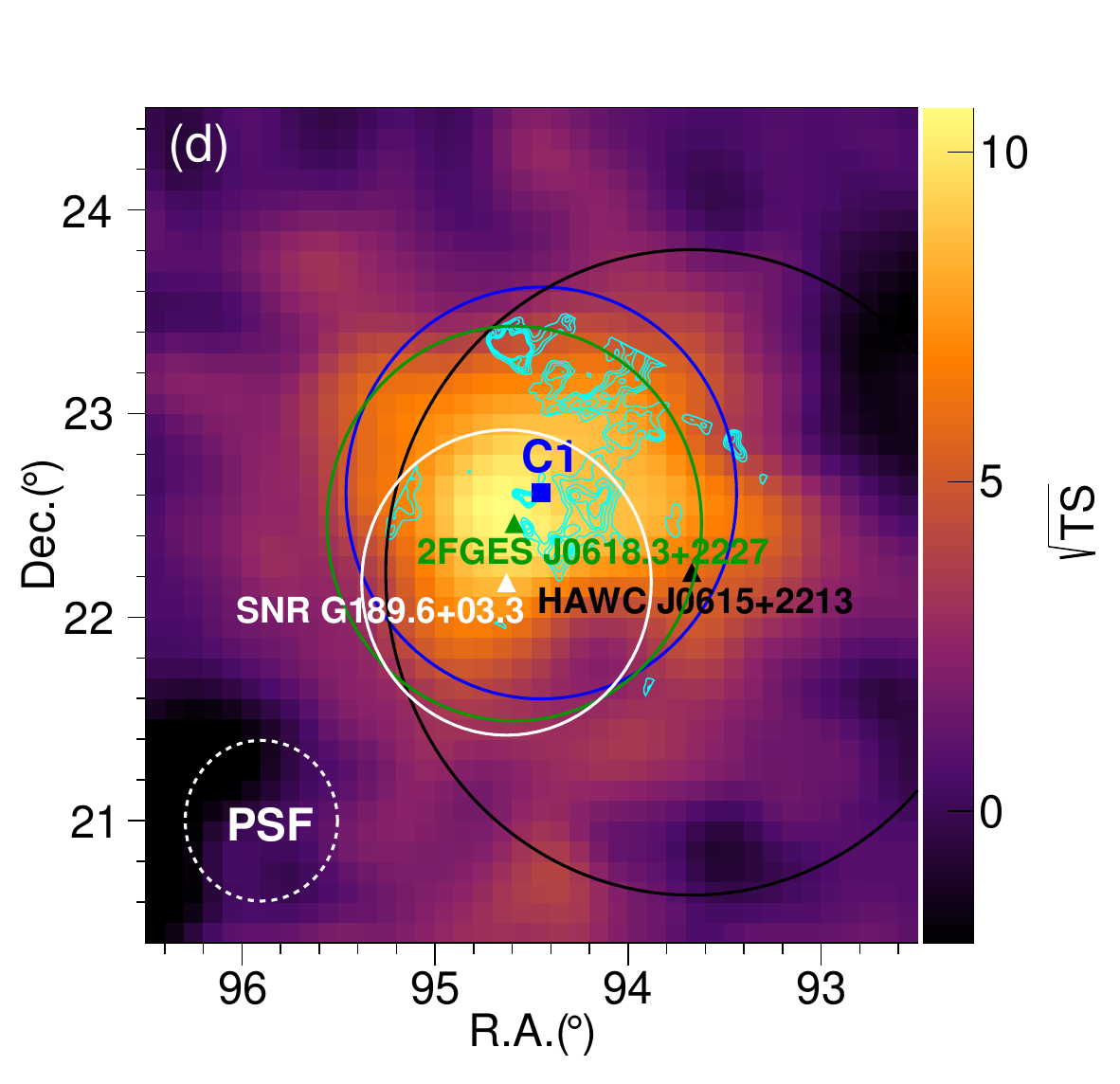}
    \caption{Gamma-ray emission from the IC~443 region. Left: Adapted from \cite{michailidis2026}. Black: S249 H\,II region (WISE 12~$\mu$m); orange: exposure-corrected eRASS1 X-ray map (0.2--5.0~keV); cyan: \textit{Fermi}-LAT TS map above 5~GeV, with IC~443 included in the model. Middle: spectral energy distribution 
    of the compact component (C0), combining \textit{Fermi}-LAT and LHAASO measurements, together with hadronic models without a proton cutoff (solid line) 
    and with a cutoff at 300~TeV (dashed line). Right: significance map of the extended component (C1), showing the spatial distribution of the molecular gas 
    and the positions and extensions of potential counterparts and gamma-ray sources identified by other instruments. 
    Adapted from \cite{caoIC4432026}.}
    \label{fig:ic443}
\end{figure*}

The analysis of 16 years of \textit{Fermi}-LAT data firmly establishes GeV emission from the radio-dim SNR G189.6$+$3.3 near IC~443 \cite{michailidis2026} (Fig.~\ref{fig:ic443}, left). Previously seen as a diffuse excess (FGES~J0619.6$+$2229; \cite{ackermann2017}), the emission follows the X-ray shell revealed by eROSITA \cite{camilloni2023}. The spatially resolved spectra favour a hadronic origin in the north, where the emission coincides with an H$\alpha$ filament at the interface with the S249 ionised cloud, and a leptonic origin in the south, where the spectrum is harder and gas is scarce. The interaction of both remnants with S249 places them at a similar distance. Their ages and separation are consistent with successive explosions of the two stars of a former binary system. 

HAWC independently finds two TeV components \cite{alfaro2025}: a compact source associated with IC~443 and a new extended source, HAWC~J0615$+$2213. The centroid of the extended component is displaced by $0.63^\circ$ from the SNR centre, and by only $0.29^\circ$ from PSR~B0611$+$22. It also has a substantially harder photon spectrum ($\Gamma=2.49\pm0.08$ versus $3.14\pm0.18$ for the compact source). Its position and hard spectrum motivate consideration of a pulsar-related origin, including a possible TeV halo around PSR~B0611$+$22, alongside an SNR interpretation.

LHAASO extends this picture to the highest energies, resolving a compact source (C0) and an extended component (C1), the latter overlapping G189.6$+$3.3 but differing in morphology from the HAWC extended source (Fig.~\ref{fig:ic443} right; \cite{caoIC4432026}). The spectrum of C0 extends beyond 30~TeV without an apparent cutoff (Fig.~\ref{fig:ic443} middle). Under the assumption of a single hadronic component, the authors derive a 95\% lower confidence limit of about 300~TeV on the proton cutoff energy (65~TeV with HAWC). While this result provides an important new constraint on particle acceleration in the IC~443 region, its interpretation is complicated by the presence of several potential accelerators within a relatively small angular distance. In particular, even a modest contribution from a neighbouring source with a harder spectrum could become significant at the highest energies, potentially affecting the inferred proton cutoff energy. CTAO's improved angular resolution will help isolate IC~443 and establish the maximum particle energy attributable to the remnant.

\section{The Boomerang region: connecting morphology and multi-wavelength modelling}

The Boomerang region offers a complementary example of the power of spatially resolved observations to disentangle neighbouring accelerators. The composite radio SNR G106.3$+$2.7 has a comet-like morphology. Its head hosts the energetic pulsar PSR~J2229$+$6114 and its pulsar wind nebula (PWN), the Boomerang, in a region containing dense atomic gas. The tail approaches molecular material after expanding into a low-density cavity. \textit{Fermi}-LAT observations reveal a hard component in the tail \cite{fang2022}. The angular resolution of MAGIC enabled the detection of both the head and the tail, with significant emission above 6~TeV only from the tail \cite{magic2023}. The displacement of the higher-energy centroid away from the pulsar and towards the tail is a particularly important indication in favour of an SNR origin of the VHE emission. Together with Tibet AS$\gamma$ observations and the detection of a photon of about 570 TeV by LHAASO~\cite{tibetG1062021,caoUHE2021}, these results support the interpretation of G106.3$+$2.7 as a candidate hadronic PeVatron.

If the UHE emission also originates from the tail, the broadband spectrum can be reproduced by protons extending to PeV energies. The question is whether a single SNR can account for these observations self-consistently.

Cristofari et al. \cite{cristofari2026} tested models of a single SNR that must simultaneously account for the size, shock dynamics and content of accelerated particles. Expansion into a clumpy medium or illumination of dense material by escaped protons can reproduce the hard TeV spectra, while a self-consistent description of the entire GeV--UHE dataset in these models would require an unusually young and energetic explosion with high acceleration efficiency. The requirements on the explosion parameters and acceleration efficiency could be relaxed in a hybrid scenario involving contributions from both the SNR and the PWN.

Large-zenith-angle observations with LST-1 and \mbox{MAGIC} extend spatially resolved studies towards higher energies \cite{carrasco2025}. CTAO, ASTRI \cite{vercellone2022} and the Large Array of Imaging Atmospheric Cherenkov Telescopes (LACT) \cite{zhang2024lact}, combined with LHAASO, radio and X-ray data, will help distinguish these scenarios.

\section{A population still to be uncovered}
\label{sec:g150}

Beyond these long-known remnants, searches for extended emission in \textit{Fermi}-LAT data, from Galactic-plane catalogues \cite{ackermann2017,abdollahi2024} to dedicated analyses at higher latitudes, complement radio surveys. Radio-faint shells such as G118.4$+$37.0 \cite{araya2023} and G288.8$-$6.3 \cite{burger2024} can have hard gamma-ray spectra and comparable radio and GeV extents. Low magnetic fields and gas densities can favour IC emission over synchrotron and pion decay, revealing remnants that would otherwise be difficult to identify.

A particularly interesting example is G150.3$+$4.5, a large ($\sim2.5^\circ$), radio-dim shell. Its hard GeV spectrum and probable low gamma-ray luminosity initially suggested a relatively young remnant in a low-density medium \cite{devin2020}. Subsequent LAT studies revealed differences between the northern and southern portions, with denser molecular material towards the south \cite{li2024}. The soft point source 4FGL~J0426.5$+$5434, projected on this region, remains unidentified.

The LHAASO analysis shows a striking energy-dependent change in morphology \cite{caoG1502026}. At lower energies, the WCDA component (A) is consistent in extension with the radio and GeV emission of the SNR. At higher energies, the KM2A component (B) is more compact and is located towards the cloud and the LAT point source. The spectrum of this component extends beyond 100~TeV, and its correlation with molecular gas suggests a possible hadronic origin. However, its spatial coincidence with the unidentified soft LAT source also motivates a scenario in which 
the UHE emission originates from a PWN powered by a yet unidentified pulsar. G150.3$+$4.5 thus illustrates both the promise of gamma-ray surveys and the challenge of distinguishing escaped CRs from neighbouring accelerators.

\section{Searching for PeVatrons beyond the bright shell}

\subsection{Escaped cosmic rays and candidate associations}

Gamma-ray emission from nearby molecular clouds can reveal CRs accelerated to high energies earlier in an SNR's evolution \cite{gabici2009}. Time-dependent modelling of confined and escaped CRs in IC~443, W51C, W44 and W28 favours maximum proton energies below the knee, diffusion coefficients below the Galactic average and acceleration efficiencies of a few to a few tens of percent \cite{celli2026,chen2026}. In W51C, emission extending to about 200~TeV \cite{caoW512024} offers a particularly compelling test of the interpretation in terms of escaped CRs illuminating a nearby cloud \cite{chen2026}. Spatially resolved measurements of the gamma-ray spectra of surrounding molecular clouds will be particularly valuable for testing the predicted energy dependence of particle escape and diffusion.

LHAASO proposes a common escape scenario for G150.3$+$4.5 (Sect.~\ref{sec:g150}) and $\gamma$-Cygni \cite{caoG1502026}: protons with a cutoff energy of about 800~TeV, released early, could account for the UHE emission towards molecular clouds. Testing this interpretation requires constraints on gas distances, escape times, diffusion and CR energetics, while accounting for the possible presence of other accelerators.

HESS~J1912$+$101 exhibits a shell-like TeV morphology \cite{abdallaShells2018}, but a possible association with PSR~J1913$+$1011 or a pulsar halo is also being explored. The source 1LHAASO~J1912$+$1014u is detected above 100~TeV. Recent GeV observations combined with CO data reveal a hard excess with a photon index of about 2.1 \cite{mizuno2026}. Models that account for electron cooling and diffuse X-ray limits favour protons, with a CR energy content above 1~GeV of order $(1$--$5)\times10^{49}$~erg depending on the adopted gas distance. The accelerator remains unidentified.

Mitchell and Celli \cite{mitchell2024} paired known SNRs with molecular clouds to model the radiation from energy-dependent escape and diffusion of CRs. The most promising candidate in that study, 1LHAASO~J1857$+$0203u, coincides with a cloud potentially illuminated by the remnant G036.6$-$0.7. Another interesting region, 1LHAASO~J1929$+$1846u, lies near the composite remnant G54.1$+$0.3. Escaped protons with PeV energies could account for the cloud emission \cite{shi2025}. These candidates highlight the importance of combining gamma-ray spectroscopy with gas kinematics and the identification of independent potential acceleration sites.

\subsection{Puppis A: from escaped cosmic rays to a potential new accelerator}

As the case of Puppis~A illustrates, searches for escaped CRs can reveal other types of accelerators. Puppis A is encountering dense material in the northeast, unlike the more tenuous southwest \cite{aruga2022}. Using 14 years of \textit{Fermi}-LAT data, Giuffrida et al. \cite{giuffrida2025} found that the gamma-ray spectra of both regions are compatible with pion decay but that a straightforward DSA model is considerably more successful for the southwestern region. Re-acceleration of pre-existing CRs is the favoured explanation for the enhanced gamma-ray emission in the interacting region.

Two hard-spectrum excesses outside the remnant, both towards dense material, were identified as promising candidates for emission from CRs escaping Puppis~A. The northern source, 4FGL~J0822.8$-$4207, has a particularly interesting counterpart: the massive young stellar object (YSO) IRAS~08211$-$4158, associated with the Herbig--Haro object HH~219 \cite{arayaYSO2022}. Both are consistent with a distance of about 1.5~kpc.

A remarkable new result is the detection of the northern source at TeV energies with H.E.S.S. (HESS~J0822$-$421; \cite{vink2026}). Detected at a significance of approximately $5.3\sigma$ in about 87 hours of observations, the source is marginally extended ($\sim4$~arcmin) and coincides with the YSO and the core of its molecular cloud. Thus, a search initially motivated by CR escape opens the exciting possibility that shocks associated with a YSO outflow accelerate particles to multi-TeV energies, pointing to a new class of VHE accelerators. Illumination of the southern cloud by CRs escaping Puppis~A remains a scenario to be tested. 

\begin{figure}[t]
    \centering
    \includegraphics[width=\columnwidth]{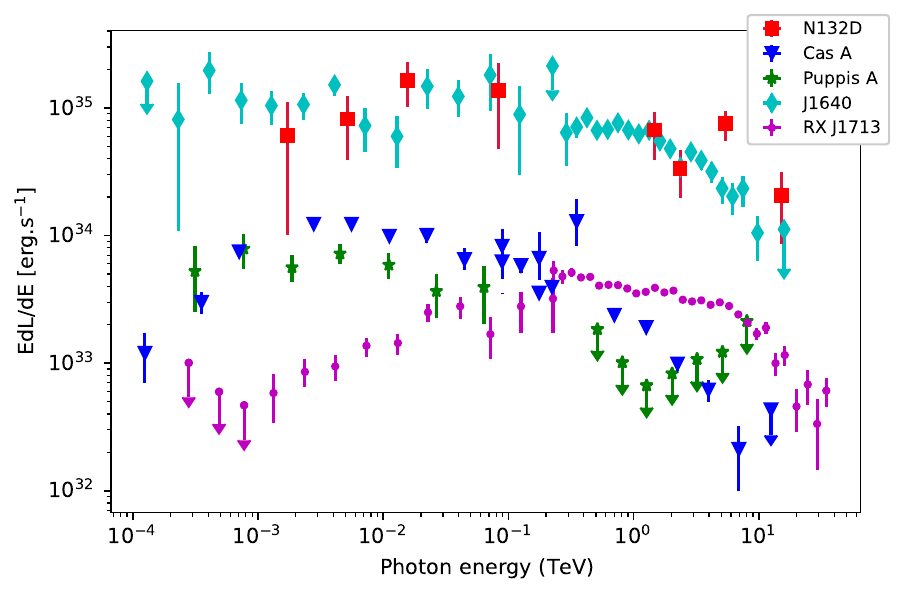}
    \caption{Comparison of differential gamma-ray luminosities, $E{\rm d}L/{\rm d}E$, of selected SNRs,
illustrating the remarkable luminosity and spectral extent of N132D despite its relatively advanced age.
From \cite{hessN132D2021}.}
    \label{fig:lmc}
\end{figure}

\section{Prospects and conclusions}

Recent observations reveal how local shock conditions regulate particle acceleration, and how UHE emission may probe particles accelerated much earlier. The challenge is to distinguish the emitting particle populations, their acceleration sites and their transport. Searches for escaped CRs may unveil new accelerators, as illustrated by the TeV source coincident with a YSO near Puppis~A, while novae provide a complementary test of shock acceleration in real time.

The improved sensitivity and angular resolution of CTAO and its Galactic Plane Survey \cite{batzofin2024,ctaoGPS2024} will extend these investigations to SNRs spanning a wider range of ages and distances. Beyond the Milky Way, N132D in the Large Magellanic Cloud (LMC) is more than an order of magnitude more luminous
at TeV energies than Cassiopeia~A despite being about 2500~yr old (Fig.~\ref{fig:lmc}), with a 95\% confidence lower limit of
8~TeV on the photon cutoff energy \cite{hessN132D2021}. This contrasts with the spectral cutoff at a few TeV measured in the much younger Cassiopeia~A. The possible interaction of N132D with a nearby molecular cloud further illustrates the role of the environment in shaping the observed gamma-ray emission. The diversity of gamma-ray luminosities and spectra
illustrates the importance of environmental conditions when comparing the acceleration properties of SNRs.
The CTAO survey of the LMC, where distances are well constrained, will enable such population studies in a
different galactic environment \cite{ctaLMC2023}.

CTAO, ASTRI and LACT will provide complementary spatially resolved observations at TeV energies, while \textit{Fermi}-LAT will probe the lower-energy particle populations. At the highest energies, the Southern Wide-field Gamma-ray Observatory (SWGO) \cite{swgo2025} will complement HAWC and LHAASO by extending sensitive UHE observations to the southern Galactic plane, including young remnants such as RX~J1713.7$-$3946 and Vela Junior. Its wide field of view will be particularly valuable for searching for emission from escaped CRs beyond the SNR shells, while the angular resolution of CTAO will help disentangle emission from neighbouring accelerators. 

Extending this coverage towards lower energies with future MeV missions such as AMEGO-X and \mbox{newASTROGAM} would provide particularly valuable constraints on the relative contributions of pion decay and electron bremsstrahlung,
which is essential for a correct assessment of the energetics of the acceleration inside remnants \cite{peron2026}.

Combined with radio, X-ray and gas observations, these measurements will enable us to identify acceleration sites and constrain acceleration efficiencies, maximum energies and particle escape. Moving beyond individual PeVatron candidates to systematic population studies, including remnants without detected UHE emission, will be essential to establish the contribution of SNRs to the Galactic CR spectrum at the knee.

\section*{Acknowledgements}
I am grateful to the organisers of Gamma~2026 for their invitation and to my colleagues in the H.E.S.S., \textit{Fermi}-LAT and CTAO collaborations for many fruitful scientific exchanges.

\printbibliography[title={References}]

\end{document}

%% file: gamma26-template.tex
\usepackage[british]{babel}
\usepackage{microtype}
\usepackage{amsmath,amsfonts,amsthm}
\usepackage[svgnames,table]{xcolor}
\definecolor{GammaDarkGreen}{rgb}{0.113,0.278,0.2745}
\definecolor{GammaCharcoal}{rgb}{0.0706, 0.0706, 0.0706}
\definecolor{GammaRed}{HTML}{B71325}
\definecolor{GammaGreen}{HTML}{004846}
\usepackage{booktabs}
\usepackage{lastpage}
\usepackage{graphicx}
\usepackage{enumitem}
\setlist{leftmargin=*,itemsep=0.4ex,parsep=0ex,topsep=0.8ex,partopsep=0ex}
\setlist[itemize]{label=\color{GammaRed}$\triangleright$}
\usepackage{sectsty}
\chapterfont{\normalfont\Large\color{GammaRed}}
\sectionfont{\normalfont\Large\color{GammaRed}}
\subsectionfont{\normalfont\large\color{GammaCharcoal}}
\subsubsectionfont{\normalfont\normalsize\color{GammaGreen}}

\usepackage{subfig}

\usepackage{caption}
\DeclareCaptionLabelFormat{abbrevfig}{\color{GammaRed}Fig.\ #2}
\DeclareCaptionLabelFormat{abbrevtab}{\color{GammaRed}Tab.\ #2}
\usepackage[pdftex]{hyperref}
\pdftrailerid{}
\hypersetup{colorlinks=true,linkcolor=GammaDarkGreen,citecolor=GammaDarkGreen,filecolor=GammaDarkGreen,urlcolor=GammaDarkGreen}

\addto\extrasenglish{%
}

\usepackage{geometry}
\usepackage[utf8]{inputenc}
\usepackage[T1]{fontenc}
\IfFileExists{nimbusmononarrow.sty}{\usepackage{nimbusmononarrow}}{}
\usepackage{tgheros}
\usepackage{sansmath}
\usepackage{fancyhdr}
\usepackage{titling}

\newcommand{\authorstyle}[1]{{\large\color{GammaCharcoal}#1}}
\newcommand{\institution}[1]{{\footnotesize\itshape\color{GammaDarkGreen}#1\/}}

\pretitle{%
    \noindent
    \begin{minipage}[t]{0.63\textwidth}\vspace{20pt}
        \LARGE\color{GammaRed}
}

\posttitle{%
    \end{minipage}%
    \hfill
    \begin{minipage}[t]{0.33\textwidth}\vspace{-50pt}
        \raggedleft
        \includegraphics[width=\linewidth]{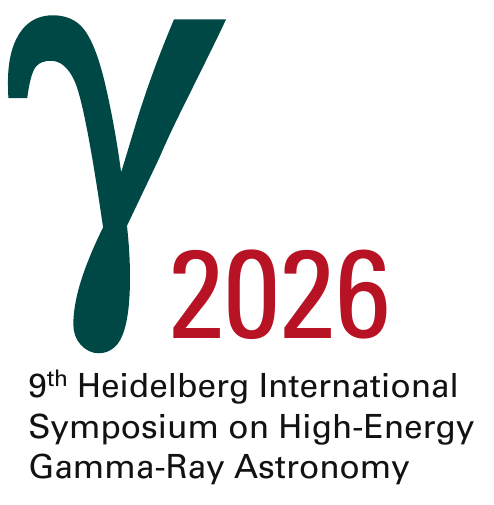}
    \end{minipage}%
}

\preauthor{\color{GammaDarkGreen}}
\postauthor{}
\predate{\begin{flushleft}\large\color{GammaRed}}
\postdate{\par\end{flushleft}}

\usepackage{lettrine}
\usepackage{xstring}

\usepackage[backend=bibtex,style=numeric-comp,sorting=none,giveninits=true,citestyle=numeric]{biblatex}
\usepackage[autostyle=true]{csquotes}